\documentclass[reprint,amsmath,amssymb,aps,pre,floatfix]{revtex4-2}

\usepackage{graphicx}
\usepackage{dcolumn}
\usepackage{bm}
\usepackage[utf8]{inputenc}

\newcommand{\s}{\langle s \rangle}
\newsavebox{\panelbox}
\newcommand{\panelydrop}{1.4em}
\newcommand{\panel}[4][0.17]{%
  \sbox{\panelbox}{\includegraphics[width=#3]{#4}}%
  \usebox{\panelbox}%
  \llap{\makebox[\wd\panelbox][l]{\hspace*{#1\wd\panelbox}%
    \raisebox{\dimexpr\ht\panelbox-\panelydrop\relax}[0pt][0pt]{#2}}}%
}

\begin{document}

\preprint{APS/123-QED}

\title{Effect of small circular grains on the clogging dynamics of polygonal particles}

\author{Julián Montero}
 \email{montero.julian@exactas.unlpam.edu.ar}
\affiliation{%
 Departamento de F\'isica, Facultad de Ciencias Exactas y Naturales,\\ Universidad Nacional de La Pampa, CONICET,\\ Uruguay 151, 6300 Santa Rosa (La Pampa), Argentina
}%

\author{Luis A. Pugnaloni}%
\affiliation{%
 Departamento de F\'isica, Facultad de Ciencias Exactas y Naturales,\\ Universidad Nacional de La Pampa, CONICET,\\ Uruguay 151, 6300 Santa Rosa (La Pampa), Argentina
}%

\author{C. Manuel Carlevaro}
\affiliation{%
 Instituto de F\'isica de L\'iquidos y Sistemas Biol\'ogicos, CONICET,\\ 59 789, 1900 La Plata, Argentina
}%
\affiliation{%
 Universidad Tecnol\'ogica Nacional, Facultad Regional La Plata,\\ Centro de Investigaci\'on en Mec\'anica Experimental y Computacional,\\ 1924 Berisso, Argentina
}%

\date{\today}

\begin{abstract}
The clogging phenomenon during hopper discharge is a central issue in the physics of granular materials. Clogs result from the formation of stable particle arches that interrupt the continuous flow through small orifices. In this work, we investigate, by means of two-dimensional numerical simulations, how the addition of small circular particles disrupts the formation of arches composed of polygonal grains. The system consists of a two-dimensional binary mixture where the majority fraction is composed of large particles of a given geometry (we study $n$-sided regular polygons and disks), while a minor part of the system (``the additive'') is made up of smaller disks. We analyze the response of the system as a function of two control parameters: the mass fraction of the additive in the mixture and the size ratio between both types of particles. To evaluate the impact of the additive on the clogging dynamics, we measure the mean avalanche size of large grains, defined as the average number of large grains discharged before an arch blocks the orifice. The results show that clogging is highly sensitive to the geometry of the large particles and to the composition of the mixture. We observe that the additive can act as either a flow-facilitating or a flow-inhibiting agent, depending on the size ratio and the mass fraction of the additive. Contrary to intuition, we find that, except for disks, large grains in the blocking arch do not sustain a higher pressure than large grains in the surrounding bulk. In contrast, additive grains in the arch sustain a substantially higher pressure than in the surrounding bulk.
\end{abstract}

                              
\maketitle


\section{Introduction}

The search for strategies to avoid clogging and enhance the flow of granular materials through narrow apertures is a fundamental problem with highly relevant applications in both industry and crowd control \cite{madrid2021, zuriguel2014, zuriguel2014review, helbing2000, souzy2020}. The clogging phenomenon during hopper discharge fundamentally results from the formation of stable arches of particles that interrupt the continuous flow through small orifices \cite{to2001, duran1998, garcimartin2010, zhang2024}. The number of grains discharged between two consecutive clogs is exponentially distributed, and its mean grows rapidly with the outlet size \cite{zuriguel2003, zuriguel2005, to2005, janda2008, thomas2015}, which has motivated the description of clogging as a transition \cite{zuriguel2014, zuriguel2014review}. Historically, mechanisms to alleviate this issue relied on active methods, such as applying vibrations to the system \cite{janda2009, mankoc2007, to2001, to2017}, as well as structural modifications like placing obstacles in front of the aperture \cite{zuriguel2011, alonso2012}. 

A particularly effective passive strategy consists of mixing grains of different sizes to mitigate clogging \cite{madrid2021}. Specifically, by introducing a minority fraction of smaller particles into the system as an additive, the net flow of the original species can be increased \cite{madrid2021, gharat2023augmented, gharat2024clogging}. These smaller particles tend to occupy the gaps and interfere with the larger grains, making potential arch structures less stable and preventing permanent arches. Mixtures of grains with other differing properties, such as soft and rigid particles, also display flow and clogging features absent in either pure system \cite{wang2021, alborzi2022, alborzi2023, alborzi2025}, while not every additive aids the flow of the original species \cite{madrid2021}.

However, the efficacy of this additive-based strategy has primarily been validated in systems composed of spherical particles or two-dimensional disks \cite{madrid2021, gharat2023augmented}. In most practical scenarios, particle shape deviates from perfect circularity, and the role of morphology in hopper discharge is critical. Particle shape deeply influences the probability of arch formation \cite{zuriguel2005, hafez2021}. It has been established that polygonal grains behave fundamentally differently from ideal disks due to the presence of flat edges, which allow for face-to-face contacts \cite{goldberg2018}. These interactions highly restrict particle rotation and increase the mechanical stability of the arches, leading to smaller avalanche sizes and a higher clogging probability compared to disk-based systems \cite{goldberg2018}. Recently, a non-monotonic dependence of the avalanche size on the content of added spheres has been reported for elongated particles \cite{bhure2024}. Since the stability of polygonal arches is closely linked to the restriction of rotations due to face-to-face contacts, it is of interest to evaluate whether the destabilization mechanism triggered by small circular grains remains effective against these more robust structures.

In this work, we investigate, by means of two-dimensional numerical simulations, how the addition of small circular particles disrupts the formation of arches composed of polygonal particles. While most previous studies on additives have focused either on vibrated systems where clogging is transient \cite{madrid2021}, or on non-vibrated systems within a continuous flow regime \cite{gharat2023augmented, gharat2024clogging}, the present work specifically addresses non-vibrated systems operating in a permanent clogging regime. We study a system consisting of a two-dimensional binary mixture where the majority part is composed of large particles of a given geometry (analyzing $n$-sided regular polygons and disks), while a minor part of the system, acting as an additive, is made up of small disks.

To characterize the discharge dynamics, we analyze the response of the system as a function of two main control parameters: the mass fraction of the additive in the mixture and the size ratio between the two types of particles. We quantify the impact of the additive on the clogging dynamics by measuring the mean avalanche size of large grains, which represents the average number of large grains discharged before an arch clogs the orifice. Additionally, we study the stress borne by the grains of each species both in the arch and in its surroundings to help identify the underlying mechanisms of arch stability. With this approach, we seek to determine under which concentrations and size ratios the additive can act as a flow facilitator or inhibitor for various original particle shapes.

\section{Computational methodology}
 
\subsection{Simulation technique}
The discharge of the granular material is simulated in two dimensions by means of a discrete element method (DEM) algorithm using the Box2D physics engine (version 2.4.2) \cite{box2d}. Particles are impenetrable (infinitely rigid) and the interaction is only defined by the restitution and friction coefficients. This library utilizes a constraint solver to handle the dynamics of interacting rigid bodies \cite{moreau1988}. At each time step, it resolves constraints on overlaps and on static friction between bodies using a Lagrange multiplier scheme. This allows the calculation of the force at each detected contact considering the Coulomb criterion for the given friction coefficient (static and dynamic friction are set equal) and the restitution coefficient. After all forces are computed, the Newton-Euler equations are solved using a symplectic Euler algorithm. We have successfully used this approach in the past, especially to study clogging in various configurations \cite{madrid2021, goldberg2018, carlevaro2024flow}. 

The equations of motion are integrated using a time step of $0.001$~s, and particles are subjected to a vertical gravitational acceleration $\vec{g} = -g\,\hat{y}$, with $g = 9.8$~m/s$^2$. Both, grain-grain and grain-wall, mechanical interactions are governed by a friction coefficient $\mu = 0.5$, chosen to represent a wide range of materials, and a low restitution coefficient $\epsilon = 0.1$ to ensure rapid energy dissipation during collisions.

\subsection{Particle properties}
The granular bed consists of a binary mixture of large (L) and small (S) particles. The diameter, $d$, and the mass, $m$, of a large circular disk are used as reference length and mass throughout this work. The large grains can take the shape of either disks (of diameter $d$) or regular convex polygons of $n=3, 4 \text{ or } 5$ vertices (e.g., pentagons, $n=5$). All large grains are constructed to have the same area $A_{\rm L} = \pi d^2/4$ and same two-dimensional density $\rho = 4m/(\pi d^2) \approx 1.273 m/d^2$. This criterion ensures that the mass $m_{\rm L}$ of every large particle is the same as the mass $m$ of a large disk no matter the shape. For polygonal grains, the circumscribed radius depends on the number of vertices, being larger than $d/2$ and increasing as $n$ decreases.

The minority species consists of small circular disks, having same density as the large grains, with diameter $d_{\rm S}$ ranging from $d_{\rm S} = 0.32d$ to $d_{\rm S} = d$, corresponding to area ratios $R_{\rm a}=A_{\rm S}/A_{\rm L}$ between $0.1$ and $1.0$. In the following, we use $R_{\rm a}$, which match the mass ratio, as a measure of the particle size ratio of the binary mixtures studied. 

The total mass of the system is fixed to be equivalent to that of $2000$ large particles ($M_{\rm total} = 2000 m$). As said, $m$ is the mass of a single large grain, no matter its shape. Any particular mixture is then prepared according to a small particle mass fraction, $\chi$, which dictates the proportion of the total mass that corresponds to the small disks. Since small disks have the same area density $\rho$ as the large grains, the mass of a small disk is $m_{\rm S} = R_{\rm a}\, m$, and the mass fraction $\chi$ coincides with the fraction of the total grain area occupied by small disks. The concentration $\chi$ was swept from $0$ (pure system of large grains) up to $\chi = 0.4$, with a finer resolution ($\Delta\chi \approx 0.01$--$0.02$) in the low-concentration regime ($\chi \lesssim 0.2$) where the clogging transition is most pronounced, and coarser sampling at higher concentrations. The fraction $\chi$ is obtained by replacing an integer number of large grains by an integer number of small circular grains of the same total mass. To accomplish this, the area ratio $R_{\rm a}$ is chosen so that an integer number of large grains can be replaced by an integer number of small grains of the same total mass (e.g., two large grains by five small ones for $R_{\rm a}=0.4$). This protocol guarantees that the total mass of the system, $M_{\rm total} = N_{\rm L}m + N_{\rm S}m_{\rm S}$, where $N_{\rm L}$ and $N_{\rm S}$ are the numbers of large and small grains, remains strictly constant across all simulations. Consequently, we decouple the effects of the mixture composition from variations in the total weight of the granular bed, which would otherwise alter the driving pressure at the outlet. This ensures an unbiased comparison of the purely geometric and topological effects induced by varying $\chi$, $d_{\rm S}$, and the shape of the large particles. 

\subsection{Silo geometry and reinjection scheme}
The container is modeled as a flat-bottom rectangular silo with a total width of $20.5d$ and a wall height of $H = 120.0d$, featuring a central discharge orifice with a radius of $R_{\rm hole}=2.0d$ at the base ($y=0$). The selected hole size allows for the occurrence of a sufficient number of clogs for statistical analysis. Larger orifices produce longer avalanches that require significantly higher computing times to encounter a clog, especially for disks. Smaller orifices prevent the flow of polygonal grains altogether, especially for triangles.

To maintain the height of the granular bed approximately constant over time, a reinjection scheme is applied. Particles that completely exit the silo and whose center of mass falls below $y=-5d$ are relocated to the top of the container. To avoid unphysical superpositions with pre-existing grains---which would otherwise lead to infinite repulsive forces and spurious pressure peaks during contact resolution---these reinjected particles are placed in a region strictly above the highest particle currently in the system, assigning them a random horizontal coordinate within safe margins of the silo walls.

\subsection{Clog detection and unjamming mechanism}\label{unjamming}
In gravity-driven discharges of granular media through small orifices, the flow is often arrested by the spontaneous formation of interlocking structures. During the simulation, when we do not detect the passage of any particle through the orifice for a period exceeding $T_{\rm jam} = 16.0 \sqrt{d/g}$ (5\,s in simulation units), we check if the kinetic energy of the grains in a region near the orifice has effectively dissipated and, if so, we consider that a permanently stable clog has occurred. The grains that passed through the orifice before the clog are considered part of an avalanche.

To generate a large number of avalanches for statistical analysis, a localized algorithmic unjamming procedure is executed. The mechanism identifies the particles that form the blocking arch, as explained in detail in Sec.~\ref{arcos}. Rather than applying an external driving force to these grains, they are removed from their positions and relocated to the top of the silo. The sudden removal of the arch causes other grains to lose their load-bearing contacts, allowing the upper ensemble to collapse under gravity and naturally resume the discharge.

\subsection{Data processing}
With the unjamming protocol, clogging events and avalanches are systematically recorded for analysis. An avalanche is defined as the sequence of grains discharged between two consecutive clogs. The primary observable is the mean avalanche size, $\s$, where the size $s$ of an avalanche is the number of large grains discharged; the small additive grains are not included in the count. To ensure robust statistics, at least $400$ avalanches are collected for each set of parameters, i.e., for every combination of small grain mass fraction $\chi$, small-grain size ratio $R_{\rm a}$, and large grain shape $n$. These avalanches are accumulated within a single long simulation per configuration, using the reinjection protocol described above, rather than by averaging over independent realizations. The error bars of $\s$ reported throughout this work are therefore the standard error of the mean computed over the avalanches of that single run. We verified that consecutive avalanches are uncorrelated (see Supplementary Material I \cite{supplementary1}), so this is a reliable estimate of the uncertainty.

\begin{figure}[tbp]
    \centering
    \includegraphics[width=0.85\columnwidth]{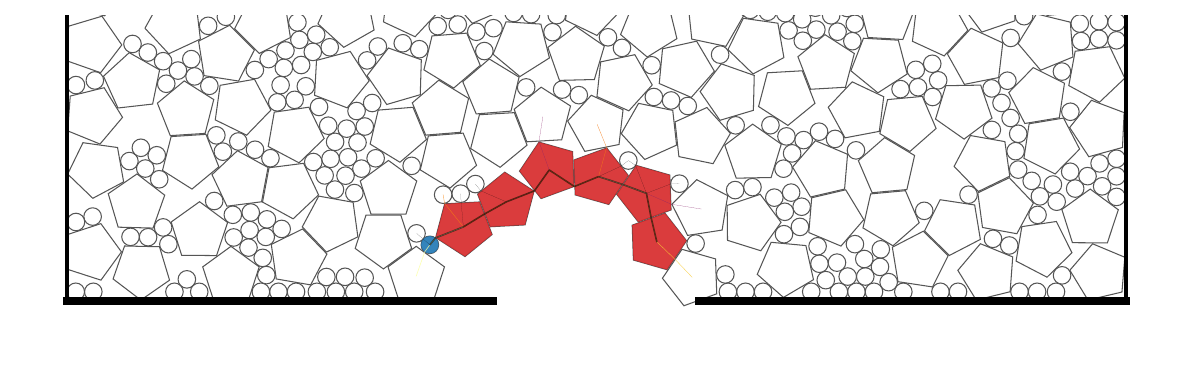} 
    \caption{Snapshot of a clogged configuration in a pentagon--disk mixture, showing the region around the orifice. Grains that belong to the detected arch are highlighted (large grains in red, small disks in blue). The dark line joining their centers is the path that bridges the discharge orifice. The remaining grains are drawn with gray outlines.}
    \label{fig:arch_detection}
\end{figure}

\subsection{Topological arch detection}\label{arcos}
Once a stable arch is formed, and immediately prior to the execution of the unjamming mechanism, we identify the particles that constitute the blocking structure. To this end, we build a contact network whose nodes are the grains and whose edges join every pair of grains in contact, as reported by Box2D; walls are not included. We identify all paths in this network connecting a grain resting on the left side of the silo base to a grain resting on the right side of the base. Among all such paths we identify the blocking arch as follows. Each edge connecting a pair of grains $i$ and $j$ is assigned a cost function $f_{\rm cost}(i,j)=10^{\max(y_i,y_j)}$, where $y$ is the height of the grains. Then, the path of minimum total cost is found using Dijkstra's algorithm \cite{dijkstra2022note}. Because the cost grows steeply with height, this choice selects the path running closest to the orifice. Finally, grains at both ends of the selected path that touch the base are removed, following a criterion similar to that of Garcimartín et al.~\cite{garcimartin2010}. The final chain of particles in this path is considered the blocking arch. Since a path contains no branches, grains in contact with the arch that do not belong to the selected chain are excluded by construction. The detection is therefore based only on the contact topology and on the grain positions, without using the contact forces.

Figure~\ref{fig:arch_detection} shows a representative arch detected with this procedure for a system of pentagons mixed with small disks. The algorithm isolates a single, continuous chain of grains in contact spanning the orifice, discarding the surrounding grains that are geometrically close to the arch but do not belong to this chain. A small disk appears inserted between two pentagonal particles, occupying an interstitial position between their flat edges.

As explained in Sec.~\ref{unjamming}, all grains in the arch detected with the above described protocol are removed and reinjected into the silo to resume flow and trigger a new avalanche. Before removing the arch, the positions and contact forces of all particles in the silo for the static clogged configuration are saved for analysis of particle stresses. 

\begin{figure}[htbp]
    \centering
    \setlength{\tabcolsep}{2pt}
    \begin{tabular}{@{} c c @{}}
        \includegraphics[width=0.48\columnwidth]{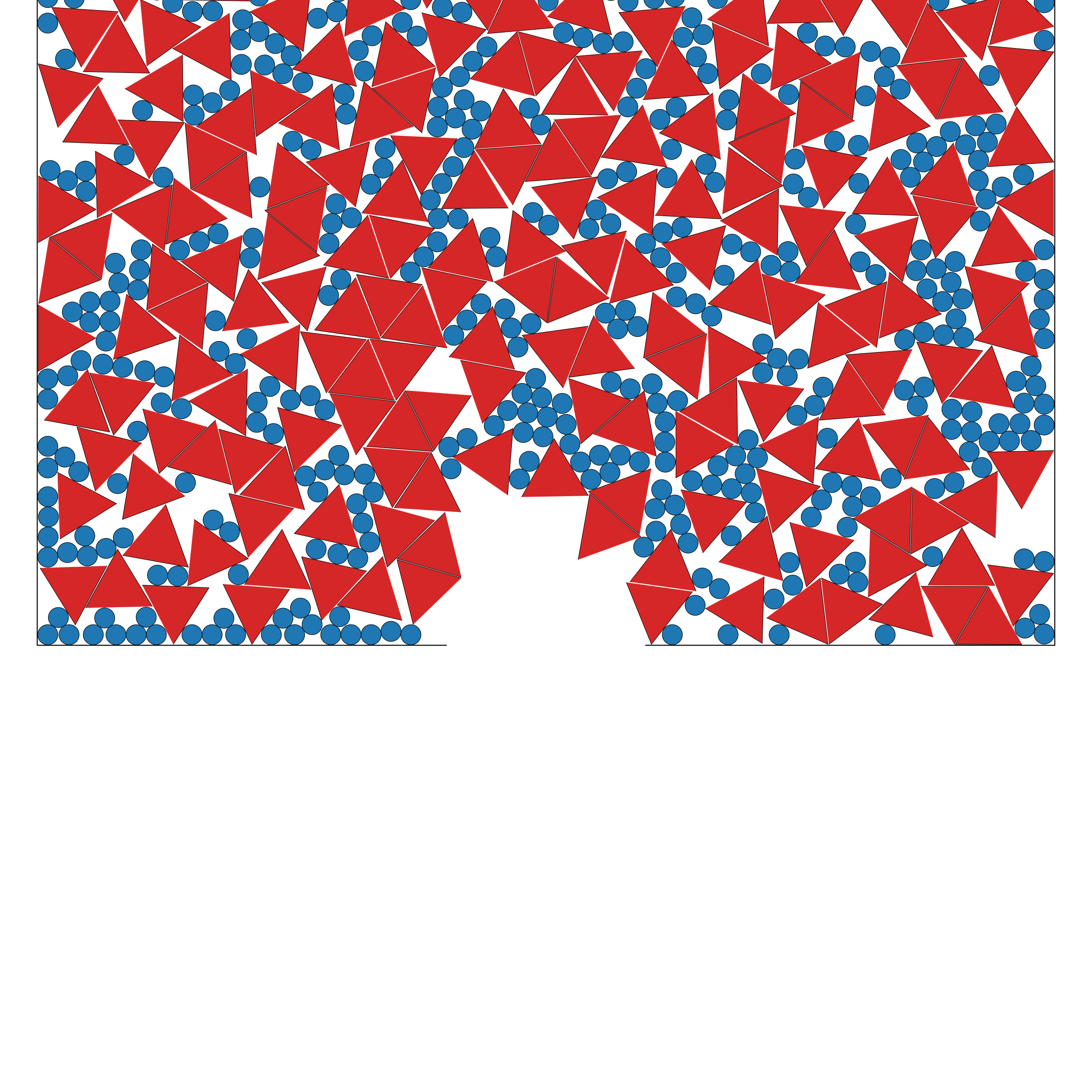} &
        \includegraphics[width=0.48\columnwidth]{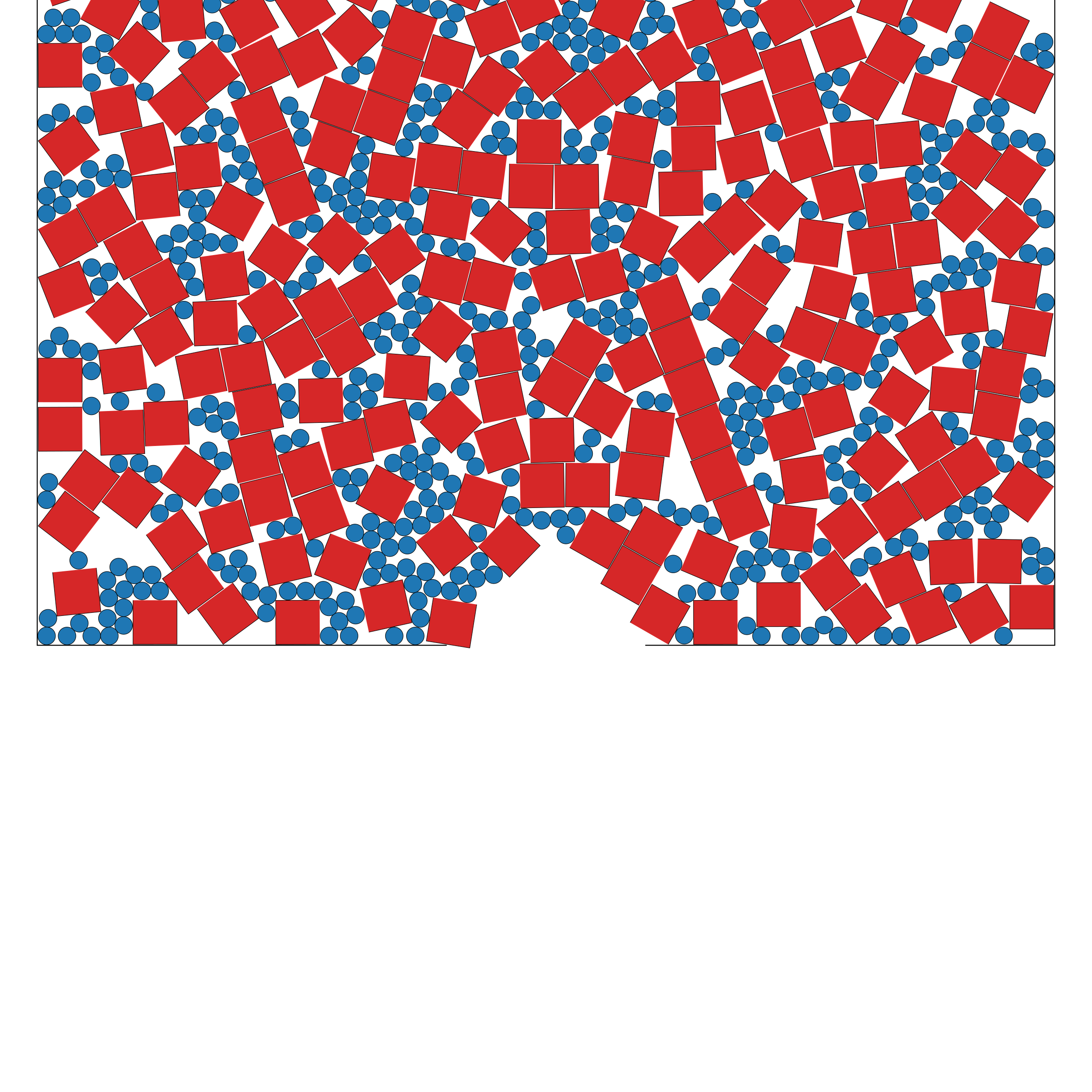} \\
        [-50pt]
        (a) & (b) \\
        [10pt]
        \includegraphics[width=0.48\columnwidth]{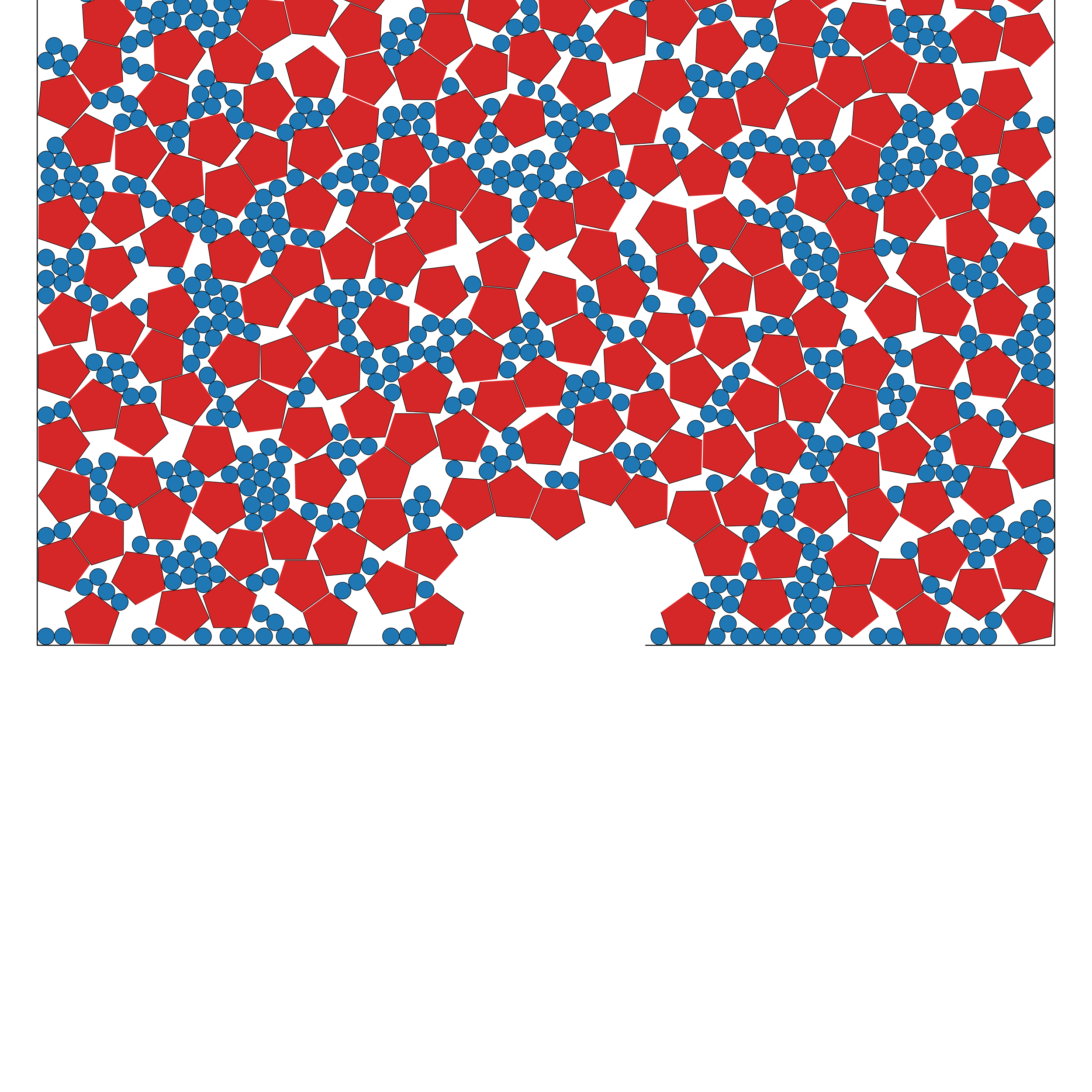} &
        \includegraphics[width=0.48\columnwidth]{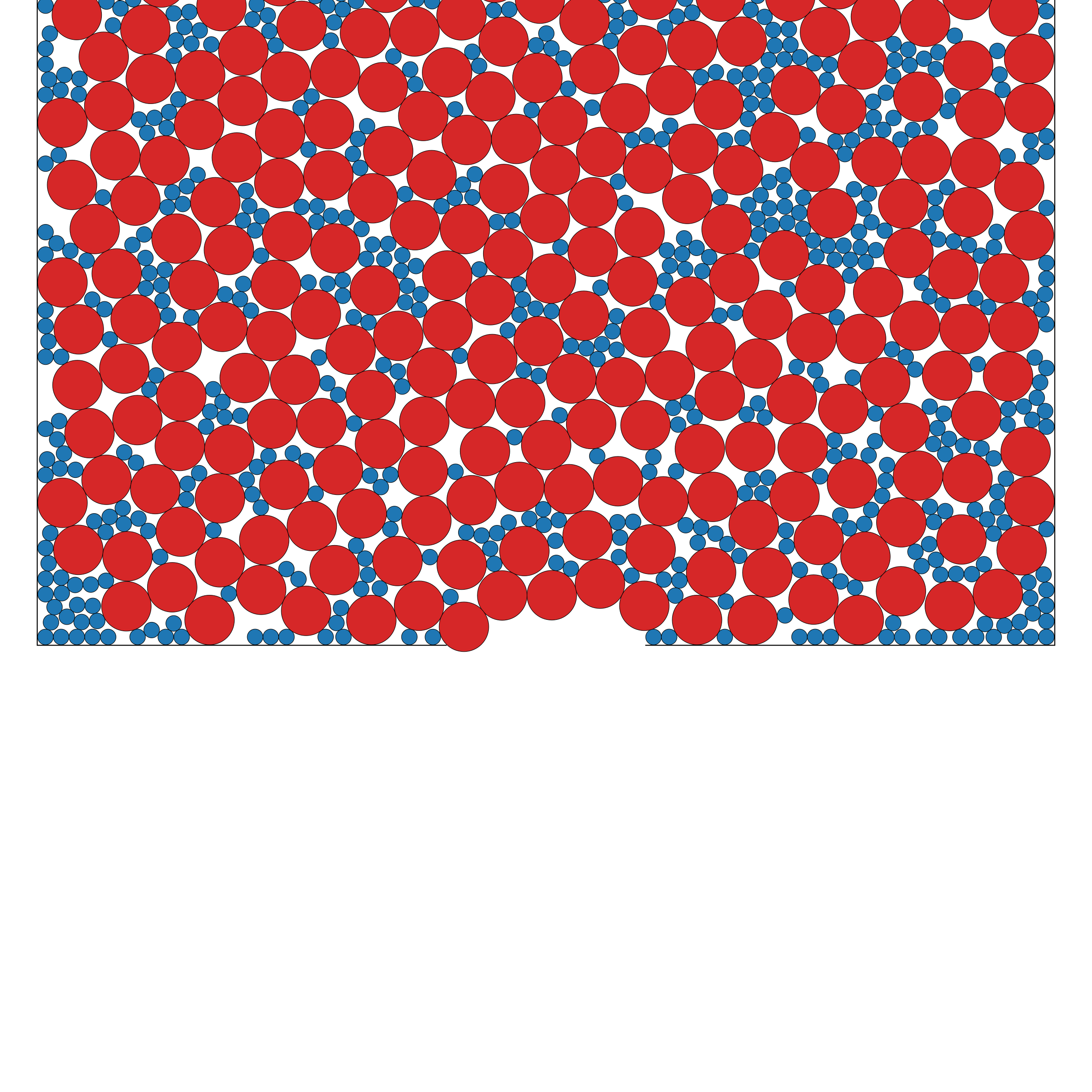} \\
        [-50pt]
        (c) & (d)
    \end{tabular}
    \caption{Snapshots of clogging events for binary mixtures with $\chi = 0.2$ and $R_{\rm a}=0.1$. (a) triangle--disk ($n=3$). (b) square--disk ($n=4$). (c) pentagon--disk ($n=5$). (d) disk--disk.}
    \label{fig:simulation}
\end{figure}

\section{Results and Discussion}

In Fig.~\ref{fig:simulation}, we show snapshots of some of the simulated mixtures with large polygons (or disks) and small disks. All snapshots correspond to clogged configurations. Movies of the discharge process are provided in Supplementary Material II \cite{supplementary2}.

\subsection{Segregation}

Segregation in binary mixtures is common in many granular flows \cite{gharat2023augmented}. If our mixed systems segregate during flow, measurements such as mean avalanche size would become time dependent. This is particularly important in a system with re-injection of grains because subsequent passes of the material partially segregated in a previous pass may enhance segregation.

\begin{figure}[h]
    \centering
    \includegraphics[width=0.85\linewidth]{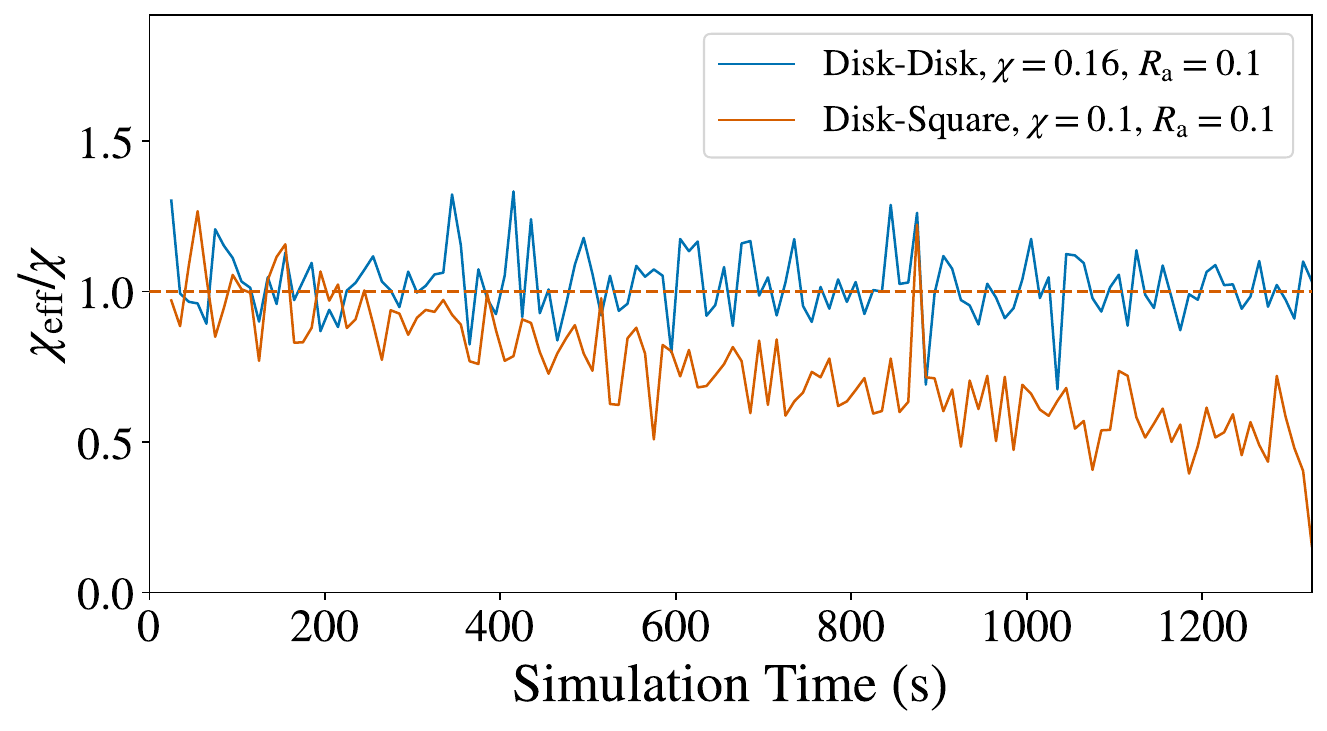}
    \caption{Temporal evolution of the normalized discharge concentration $\chi_{\rm eff}(t)/\chi$, measured over time windows of $10$~s, for a disk--disk mixture ($\chi = 0.16$, $R_{\rm a}=0.1$, blue line) and a mixture of large disks and small squares ($\chi = 0.1$, $R_{\rm a}=0.1$, orange line). In each case, $\chi_{\rm eff}$ is normalized by the concentration actually present in the silo. The dashed line marks $\chi_{\rm eff}=\chi$.}
    \label{fig:chi_eff}
\end{figure}

The homogeneity of the mixture is monitored by calculating the effective discharge concentration $\chi_{\rm eff}(t)$, the time evolution of the mass fraction of small grains in the outflow. Comparing $\chi_{\rm eff}$ with the global bulk concentration $\chi$ allows for the evaluation of flow segregation. In Fig.~\ref{fig:chi_eff} (blue line), we show  $\chi_{\rm eff}/\chi$ for the disk--disk ($R_{\rm a}=0.1$) system at an overall concentration of $\chi = 0.16$. The effective discharge concentration $\chi_{\rm eff}(t)$ fluctuates around the global value throughout the entire simulation, without any systematic drift or long-term trend. This steady behavior indicates that the small disks are continuously incorporated into the outflow at a rate consistent with their bulk proportion. Consistent values of $\chi_{\rm eff} \approx \chi$ indicate a homogeneous discharge, confirming that the small added particles do not percolate prematurely but flow integrally with the granular bed.

We monitored $\chi_{\rm eff}(t)$ for all the mixtures with small disks presented in this work, and none of them shows segregation. In contrast, segregation does occur when the small grains are not circular. Figure~\ref{fig:chi_eff} shows results for a mixture of large disks and small squares (orange line). Although initially the concentration of small grains discharged coincides with that of the global concentration in the silo, $\chi_{\rm eff}/\chi$ decreases over time, and the concentration at the end of the run is about $45\%$ lower than at the beginning. In Supplementary Material I \cite{supplementary1} we show sample snapshots that demonstrate that this is caused by a systematic accumulation of small square particles on the side walls of the silo. To focus on systems that we can warrant to be in a steady state, we have only considered mixtures where the small added grains are disks and made sure that segregation is not observed.

\subsection{Avalanche size statistics}
\begin{figure}[htbp]
\centering
\includegraphics[width=0.85\columnwidth]{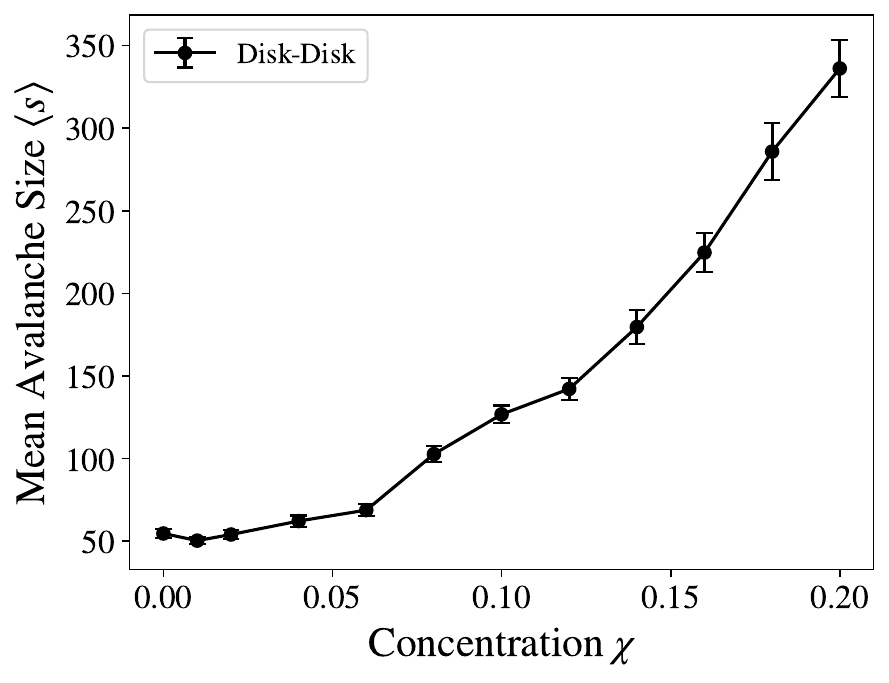}
\caption{Mean avalanche size $\s$ as a function of mass concentration of small grains for the disk--disk binary mixture at $R_{\rm a}=0.1$. The error bars correspond to the standard error of the mean.}
\label{fig:additive_linear_disk_disk}
\end{figure}

In Fig.~\ref{fig:additive_linear_disk_disk} we plot $\s$ as a function of $\chi$ for $R_{\rm a}=0.1$ for the disk--disk mixtures. The mean avalanche size does not vary much up to $\chi \approx 0.05$ (i.e., 5\% in mass). However, it grows steadily for $\chi>0.05$, reaching about six times the pure-system value by $\chi=0.2$. We recall here that the avalanche size, as we define it, does not include the small grains flown out. The addition of small disks produces a large increase in the mean avalanche size of the original large particles. We have not explored larger values of $\chi$ because this leads to extremely large avalanches that are very demanding in terms of CPU time.

\begin{figure}[htbp]
\centering
\includegraphics[width=0.85\columnwidth]{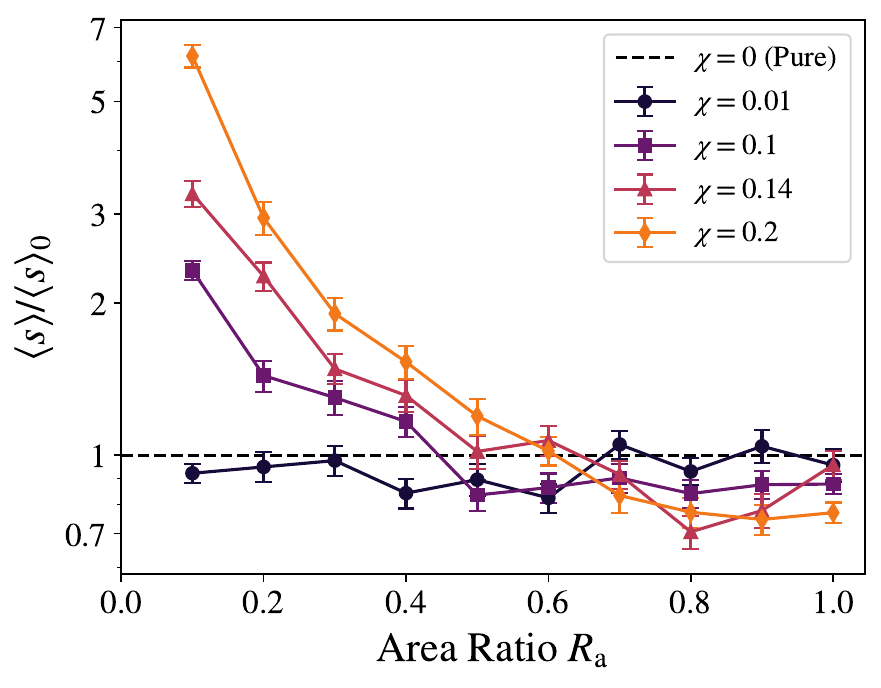}
\caption{Mean avalanche size normalized by its value in the pure large-disk system, $\s/\s_0$ (logarithmic scale), as a function of the particle area ratio $R_{\rm a}$ for various concentrations $\chi$ for the disk--disk mixtures. The horizontal dashed line ($\s/\s_0=1$) corresponds to the pure large-particle system (i.e., $\chi=0$). Error bars correspond to the standard error of the mean.}
\label{fig:discog_discoc_area_ratio}
\end{figure}

The effect of the relative size of the additive particles is shown in Fig.~\ref{fig:discog_discoc_area_ratio}, which displays $\s/\s_0$ against $R_{\rm a}$ for various concentrations $\chi$ in the disk--disk system. As a reference, the pure system of large disks corresponds to the horizontal dashed line, $\s/\s_0=1$. For very small $\chi$, the deviation from a pure system is negligible no matter the size of the additive grains. As the concentration increases, the value of $\s$ gets reduced if $R_{\rm a}\approx 1.0$. This is so because if the additive grains are identical to the original disks, the overall clogging dynamics is not altered. However, the value of $\s$ includes only the number of particles of the primary species, which now are only a portion of the total discharged material. Interestingly, when the size of the additives is decreased from $R_{\rm a}=1.0$, the size of avalanches (in number of original grains) increases, eventually surpassing the mean avalanche size of the pure, only large grains system. This is consistent with previous observations in vibrated silos \cite{madrid2021}. The effect is a result of a competition between the reduction of clogging caused by the small grains and the portion of the avalanche that is composed of the small particles. As the mass concentration $\chi$ decreases the crossover between an effective reduction to an effective increase in $\s$ moves towards smaller $R_{\rm a}$, i.e., smaller additives.

We now turn to the other three particle geometries studied in this work. Clogging is highly sensitive to the geometry of the large particles and the mixture configuration. Given that $\s$ varies over wide ranges depending on these parameters, in the rest of the paper we use $\ln(\s + 1)$ for comparisons. 

\begin{figure*}[t]
    \centering
    \renewcommand{\panelydrop}{2.0em}
    \panel[0.15]{(a)}{0.85\columnwidth}{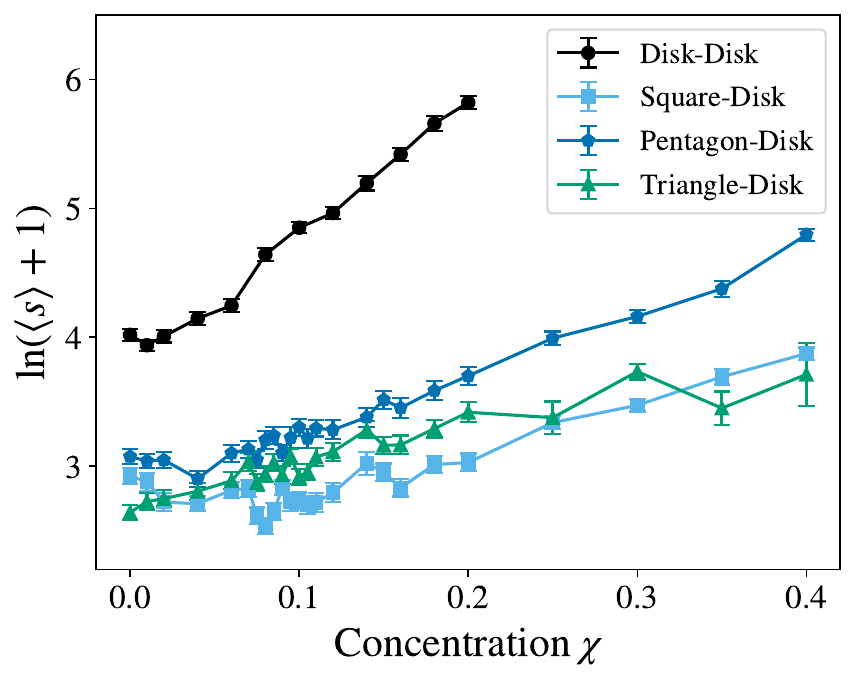}\hspace{8pt}
    \panel[0.88]{(b)}{0.85\columnwidth}{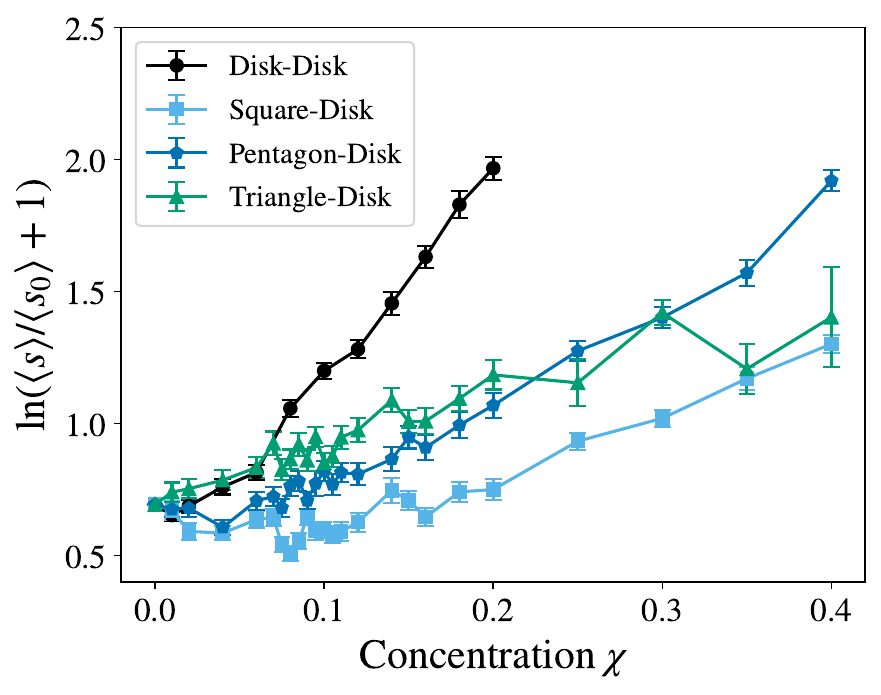}
    \caption{(a) Logarithm of the mean avalanche size, $\ln(\s+1)$, as a function of the mass concentration $\chi$ of small disks for four binary mixtures: disk--disk, square--disk, pentagon--disk, and triangle--disk, at $R_{\rm a}=0.1$. The disk--disk curve is only shown up to $\chi=0.2$, beyond which clogging events become too rare to collect reliable statistics. (b) $\ln(\s/\s_0+1)$, where $\s_0$ is the mean avalanche size of the corresponding pure system ($\chi=0$).}
    \label{fig:mean_avalanche_trend}
\end{figure*}

Figure~\ref{fig:mean_avalanche_trend}(a) compares the mean avalanche size as a function of $\chi$ for all four large-grain geometries at $R_{\rm a}=0.1$. In the pure systems ($\chi=0$), $\s$ is very different for each geometry, decreasing in the order disks, pentagons, squares, and triangles. In all cases the mixtures with a high content of small disks achieve larger $\s$ than the corresponding pure system. However, polygonal grains always present much smaller avalanches than disks, to the extent that we can study concentrations up to $\chi=0.4$ with a reasonable computing effort for the polygonal particles. It is important to note that the mean avalanche size is not monotonic with $\chi$ for all particle shapes as we discuss below.

To compare more directly the relative change in avalanche size with respect to the pure system, Fig.~\ref{fig:mean_avalanche_trend}(b) shows $\ln(\s/\s_0+1)$, where $\s_0$ is the value at $\chi=0$ for each geometry. In this normalized view, it becomes clear that the relative avalanche size increases much faster with $\chi$ for disks than for the polygonal grains. Also, a clear initial decrease at small concentrations is present in the case of squares. Hence, mixing very small disks ($R_{\rm a}=0.1$) can in practice reduce the avalanche size at low concentrations. In the following paragraph we show that, at a closer look, this detrimental effect occurs for all particle shapes except triangles.

\begin{figure*}[t]
\centering
\renewcommand{\panelydrop}{1.5em}
\panel{(a)}{0.65\columnwidth}{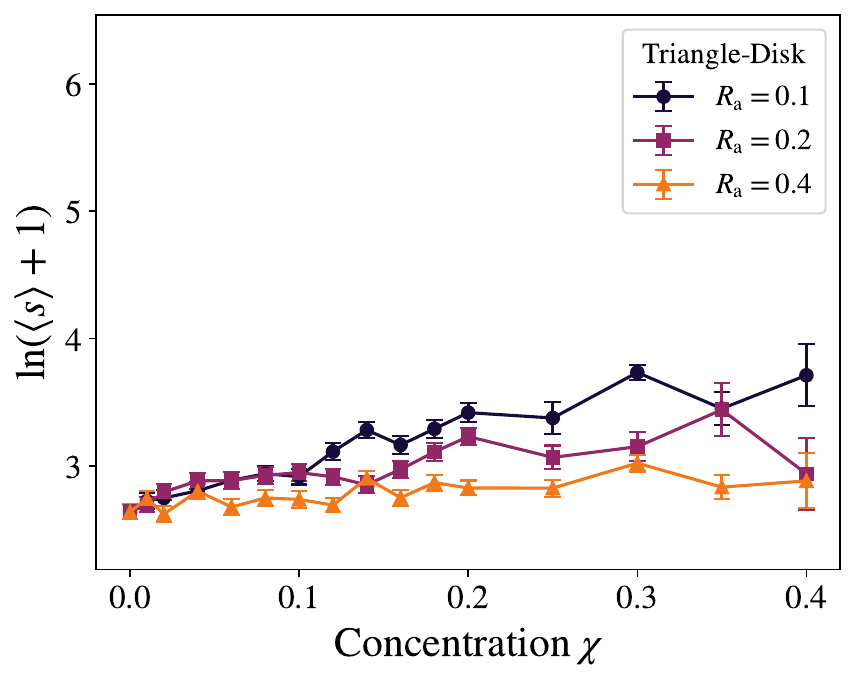}\hspace{8pt}
\panel{(b)}{0.65\columnwidth}{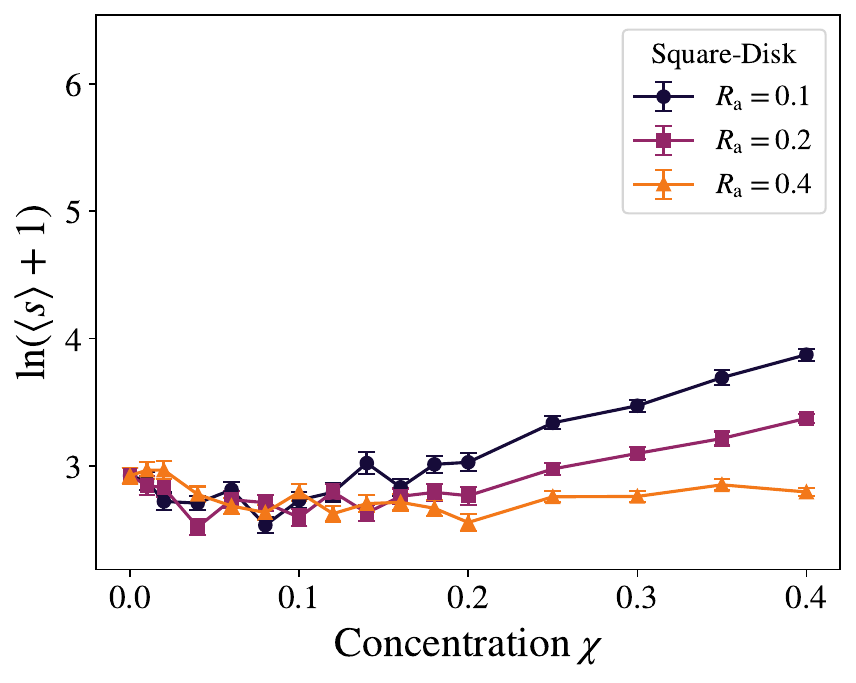}\\[4pt]
\panel{(c)}{0.65\columnwidth}{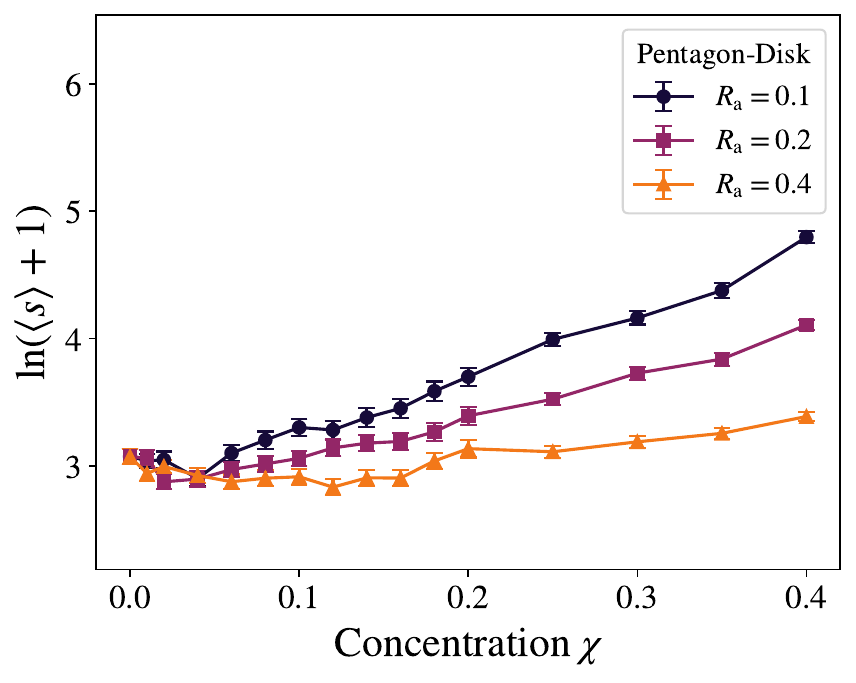}\hspace{8pt}
\panel{(d)}{0.65\columnwidth}{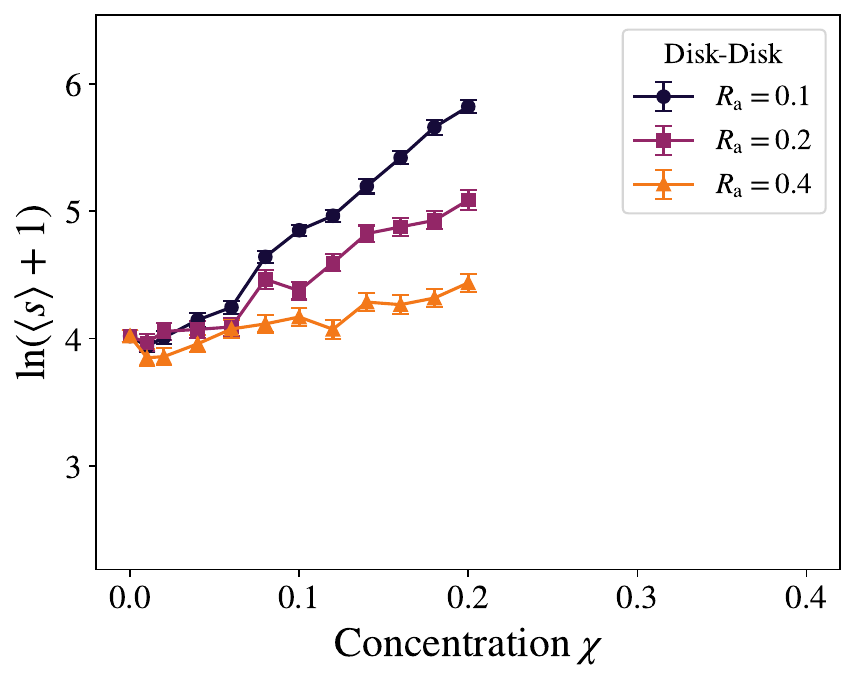}
\caption{$\ln(\s+1)$ as a function of $\chi$ for different area ratios $R_{\rm a}$ for the various mixtures: (a) triangle--disk, (b) square--disk, (c) pentagon--disk, and (d) disk--disk. Error bars correspond to the standard error of the mean.}
\label{fig:cuadg_discoc_clogging}
\end{figure*}

In Fig.~\ref{fig:cuadg_discoc_clogging} we show $\ln(\s+1)$ as a function of $\chi$ for various area ratios $R_{\rm a}$ for the different large-grain shapes studied. This plot illustrates the coupled effect of the mass fraction $\chi$ and the area ratio $R_{\rm a}$ of the small disks. Squares, pentagons and disks present an initial decrease of $\s$ when small disks are added at low concentrations. This non-monotonic dependence of the mean avalanche size on the additive content is consistent with the minimum recently reported for elongated particles mixed with spheres~\cite{bhure2024}. The range of ``detrimental'' concentrations narrows as $R_{\rm a}$ decreases, and the effect is particularly evident in the square--disk mixtures, as noted above. This initial minimum can be understood from the interpretation of Fig.~\ref{fig:discog_discoc_area_ratio}: a smaller $\s$ is expected if the destabilization of the arches caused by the small disks does not compensate for the portion of the avalanche occupied by the additive, which must be discharged along with the main species. This effect is more evident for larger additive disks, as can be observed in Fig.~\ref{fig:cuadg_discoc_clogging}(b--d). For the smallest disks explored ($R_{\rm a}=0.1$), an increase of the mean avalanche size requires a minimum mass concentration of about $0.2$ for squares, $0.06$ for pentagons and $0.05$ for disks. Beyond this point, the rate of increase of $\s$ with $\chi$ is much faster for disks, followed by pentagons and squares. We speculate that regular polygons with a larger number of vertices will further approach the behavior of disks.

The behavior of triangles in Fig.~\ref{fig:cuadg_discoc_clogging}(a) is peculiar. For these particles, which are the ones that clog the most in the pure systems, no measurable decrease in $\s$ at low $\chi$ was observed even for relatively large additive disks of $R_{\rm a}=0.4$. For this shape any addition of small disks helps increase the effective avalanche size.

\subsection{Arch composition}\label{sec:arch_composition}
\begin{figure}[b]
\centering
\includegraphics[width=0.85\columnwidth]{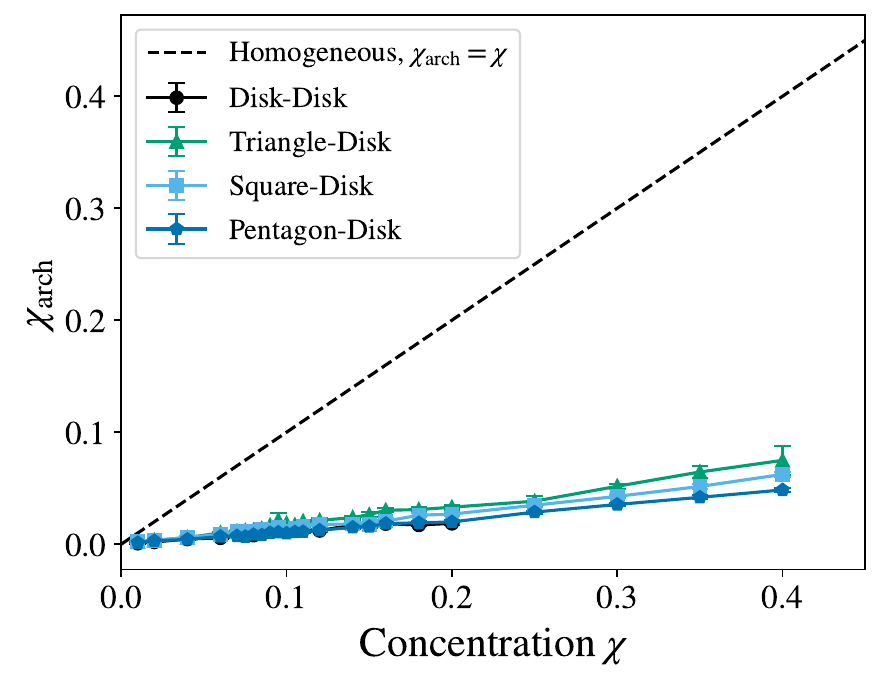}
\caption{Mass fraction of small disks in the clogging arches, $\chi_{\rm arch}$, averaged over arches, as a function of the mass fraction $\chi$ of small disks in the mixture, for $R_{\rm a}=0.1$. The dashed line corresponds to a random incorporation of grains into the arch, $\chi_{\rm arch}=\chi$. Error bars are standard errors of the mean.}
\label{fig:arches}
\end{figure}

The composition of the clogging arches identified as described in Sec.~\ref{arcos} is characterized by the mass fraction of small disks in the arch, $\chi_{\rm arch} = R_{\rm a}N_{\rm S}^{\rm arch}/(R_{\rm a}N_{\rm S}^{\rm arch}+N_{\rm L}^{\rm arch})$, where $N_{\rm S}^{\rm arch}$ and $N_{\rm L}^{\rm arch}$ are the numbers of small and large grains in the arch. Figure~\ref{fig:arches} shows $\chi_{\rm arch}$ as a function of $\chi$ for different large particle shapes and small disks of $R_{\rm a}=0.1$. A random incorporation of grains into the arches would yield $\chi_{\rm arch}=\chi$ (dashed line in Fig.~\ref{fig:arches}). For all four large-grain shapes, $\chi_{\rm arch}$ lies far below $\chi$ and grows roughly linear as $\chi_{\rm arch}\approx0.12\chi$. This indicates that small disks contribute to the mass of the arch about eight times less than to the bulk mixture. Clogging arches are thus formed predominantly by large grains. Small disks are slightly more common in the arches of triangles than in those of disks and pentagons.

It should be noted that only arches leading to a permanent clog are detected and analyzed, so that $\chi_{\rm arch}$ characterizes the stable arches rather than all the arches that form transiently during the discharge. The strong under-representation of small disks in these arches is consistent with the destabilizing role of the additive. Arches that incorporate small disks would be less likely to survive and produce a stable clog, in line with the increase of $\s$ with $\chi$ (see Fig.~\ref{fig:mean_avalanche_trend}). Since transient arches are not recorded, we cannot directly compare their composition with that of stable ones, and the low fraction of small disks in stable arches may also be partly due to the ease with which small disks, much smaller than the orifice, pass through it without being trapped.

\subsection{Arch geometry}\label{arch_geometry}
\begin{figure}[b]
\centering
\includegraphics[width=0.85\columnwidth]{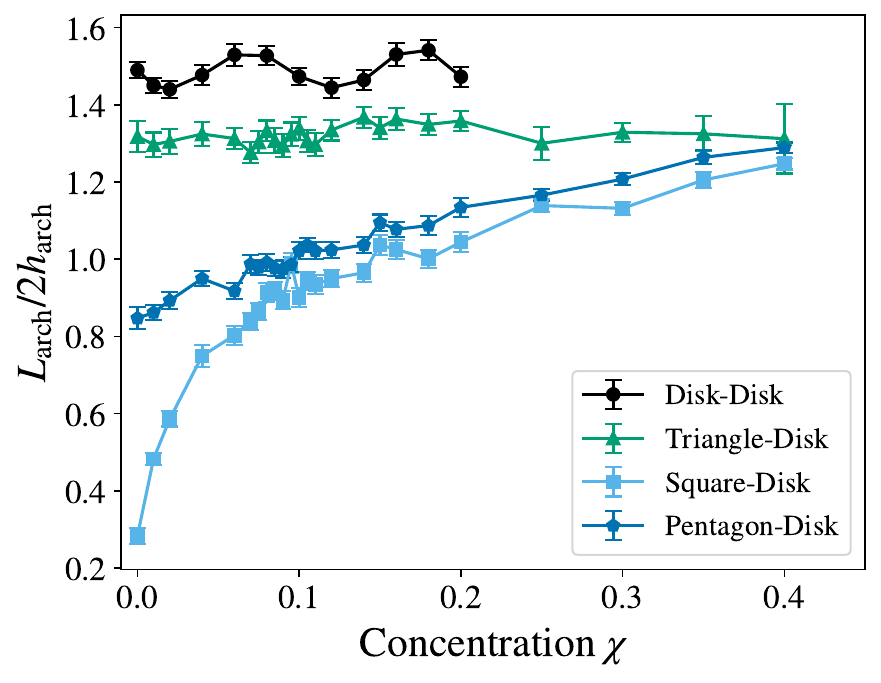}
\caption{Arch aspect ratio $L_{\rm arch}/2h_{\rm arch}$ as a function of the concentration $\chi$ of small disks for the four large-grain shapes, at $R_{\rm a}=0.1$. The points at $\chi=0$ correspond to the pure large-grain systems. Error bars are bootstrap standard errors over arches.}
\label{fig:arch_geometry}
\end{figure}

To determine how the inclusion of small disks alters the spatial configuration of the arches, we compute the arch aspect ratio $L_{\rm arch}/2h_{\rm arch}$. Here, $L_{\rm arch}$ is the horizontal distance between the centers of the two end grains of the arch, one on the right and one on the left of the orifice, and $h_{\rm arch}$ is the vertical distance between the centers of its highest and lowest grains. The aspect ratio compares the half-span of the arch with its height, so that flatter arches have larger values. Figure~\ref{fig:arch_geometry} shows the aspect ratio as a function of $\chi$. For squares and pentagons, the aspect ratio increases markedly with $\chi$, i.e., arches become flatter as more small disks are added. This effect is strongest for squares, whose aspect ratio almost doubles already at the smallest concentration studied ($\chi=0.01$), where their mean avalanche size is still below that of the pure system [Fig.~\ref{fig:cuadg_discoc_clogging}(b)]. The flattening then continues as $\chi$ increases, and at the highest concentrations the aspect ratio of square arches approaches that of triangles. In contrast, for disks and triangles the aspect ratio remains essentially constant within fluctuations over the whole range of $\chi$ studied. Triangles are particularly interesting: they clog the most in the pure system, yet they form flat arches, close to those of disks, in agreement with the observation by Goldberg et al.~\cite{goldberg2018}. The addition of small disks to the large triangles does not modify their arch aspect ratio while the size of avalanches clearly increases. Therefore, the arch shape alone does not determine the avalanche statistics.

\begin{figure*}[t]
\centering
\renewcommand{\panelydrop}{1.5em}
\panel{(a)}{0.8\columnwidth}{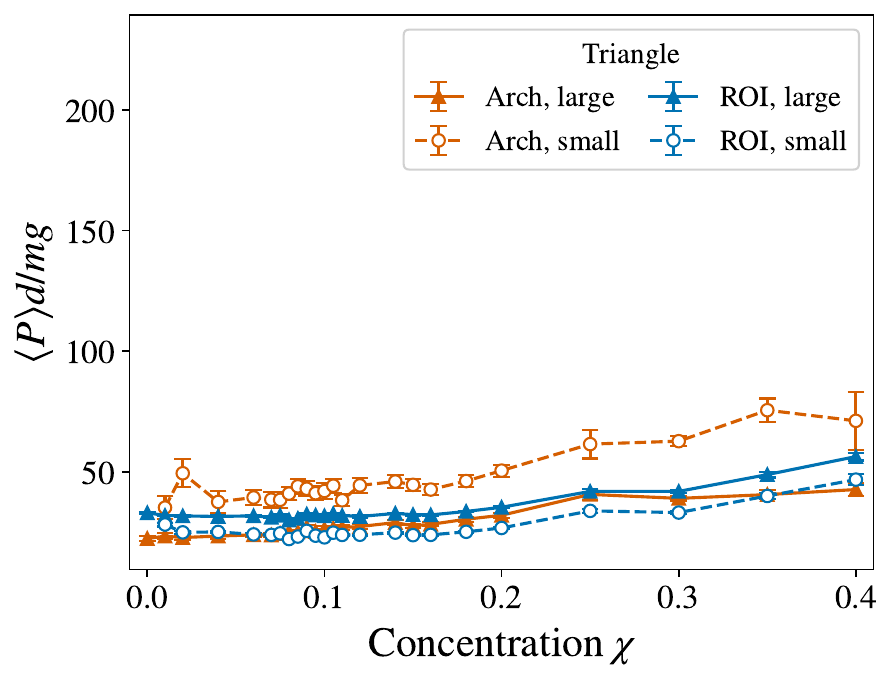}\hspace{8pt}
\panel{(b)}{0.8\columnwidth}{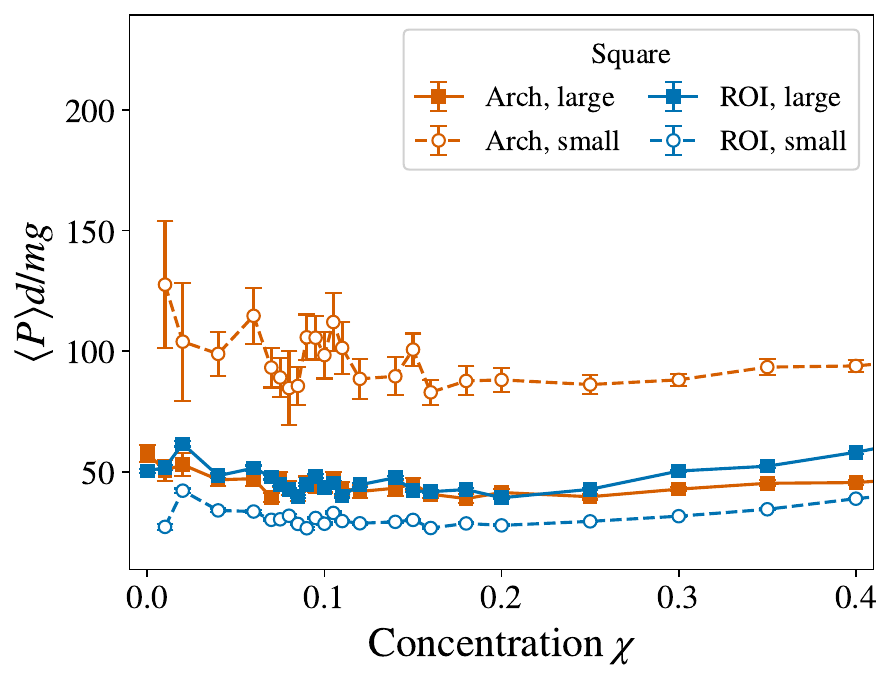}\\[4pt]
\panel{(c)}{0.8\columnwidth}{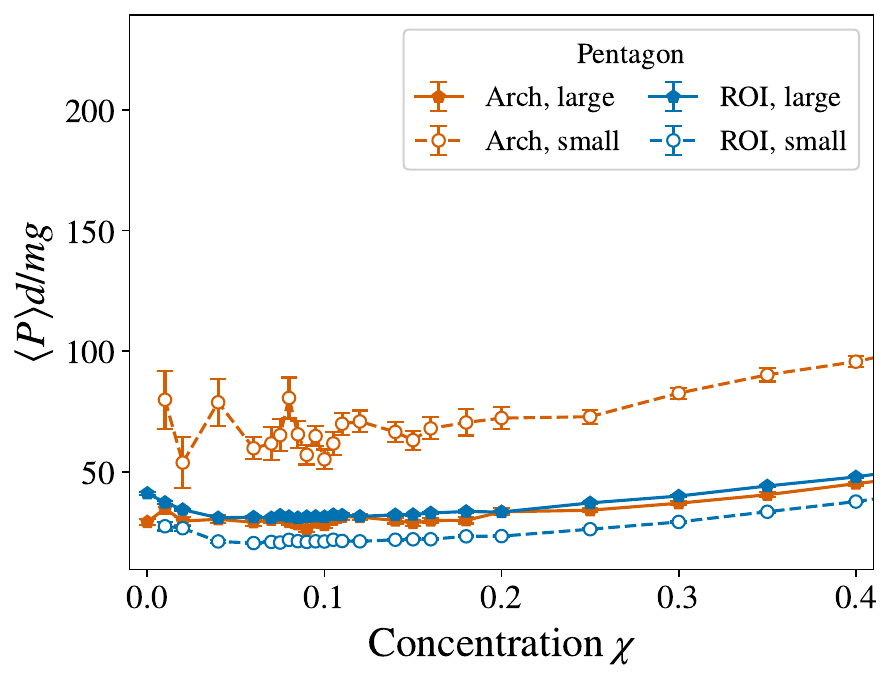}\hspace{8pt}
\panel{(d)}{0.8\columnwidth}{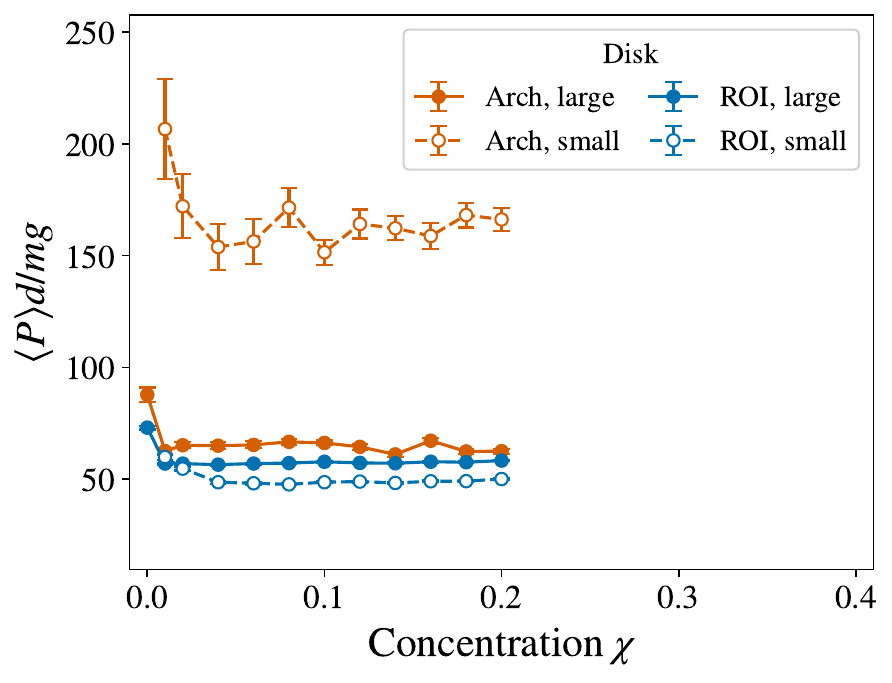}
\caption{Reduced mean pressure $\langle P\rangle d/mg$ sustained by large grains (solid lines) and small disks (dashed lines) within the arch (orange) and within the ROI (blue) as a function of $\chi$ at an area ratio of $R_{\rm a}=0.1$. (a) Triangle--disk, (b) square--disk, (c) pentagon--disk and (d) disk--disk mixtures.}
\label{fig:contact_force_1}
\end{figure*}

\subsection{Arch stress}\label{sec:contact_forces}
To further characterize the micro-mechanical origin of the destabilization mechanism, we examine the pressure sustained by each particle species within the arch and within its surroundings. For every grain $i$, we build the particle stress tensor $\sigma^{i}_{\alpha\beta}=A_i^{-1}\sum_{j}{f^{ij}_\alpha r_\beta^{ij}}$ from its contact forces $\vec{f}^{ij}$, the vectors $\vec{r}^{ij}$ from the center of mass of the grain to each contact, and the grain area $A_i$. The Cartesian components are indicated by $\alpha$ and $\beta$. In our 2D system $\sigma$ has units of force per unit length and, since the clogged configurations are static, the tensor is symmetric. It is important to point out that edge-to-edge contacts are treated by Box2D as two point contacts, and both are included individually in the sum over contacts of each grain. The pressure of grain $i$ is $P_i={\rm Tr}[\sigma^{(i)}]/2$, and we compute the mean pressure of a set of grains as the area-weighted average $\langle P\rangle=\sum_i P_iA_i/\sum_i A_i$. This average is computed separately for large grains and small disks, within two spatial regions: (i) the identified arch particles (see Sec.~\ref{arcos}), and (ii) a region of interest (ROI) surrounding the arch that excludes the arch particles. Denoting by $y_{\min}^{\rm arch}$ and $y_{\max}^{\rm arch}$ the heights of the lowest and highest grain centers of the arch, the ROI contains all grains not belonging to the arch whose centers lie in the horizontal band $y_{\min}^{\rm arch} \le y \le y_{\max}^{\rm arch}$, which spans the whole width of the silo.

Fig.~\ref{fig:contact_force_1} shows $\langle P\rangle$ for large grains and small disks, both within the arch and within the ROI, as a function of $\chi$, for the four large-grain geometries at an area ratio of $R_{\rm a} = 0.1$. In all cases, the pressure sustained by small disks within the arch is markedly higher than that of large grains, by a factor of about $1.6$ for triangles, $2.1$--$2.2$ for squares and pentagons, and $2.5$ for disks. This is consistent with the fact that small and large grains are subjected to similar contact forces in the arch, some of them actually being shared contacts; however, large grains have perimeters at least threefold that of the small grains, leading to lower force per unit length on these larger 2D grains. 

In the ROI, large grains sustain a moderately higher pressure than small disks, by a factor of about $1.2$ for disks and $1.3$--$1.5$ for the polygonal grains, as expected from the larger fraction of rattlers in the bulk, which sustain only their own weight, among the small disks. We note that in an arch no particle can be a rattler.

Small disks are consistently under much greater pressure within the arch than in the ROI, for all four geometries. Hence, although small disks are rarely found in stable arches (Sec.~\ref{sec:arch_composition}), those that do become part of the load-bearing structure play a disproportionate role in terms of supporting pressure. Large grains show no such common trend. For disks, the pressure that large grains sustain within the arch remains above the ROI value over the whole range of $\chi$. For triangles and pentagons the relation is reversed, with large grains in the ROI sustaining a higher pressure than those within the arch, a difference that is comparatively large for triangles. For squares, both pressures are comparable up to $\chi \approx 0.2$, and the ROI value becomes the larger one beyond this concentration. It is especially striking that, with the only exception of disks, large grains in the arch are not more stressed than those in their surroundings.

The dependence on $\chi$ also differs among shapes. For disks, the pressures drop sharply as soon as small disks are added ($\chi=0.01$) and then remain essentially constant up to $\chi=0.2$. For the polygonal grains, the pressures vary little up to $\chi \approx 0.2$ (for squares they even decrease slightly), but then pressure increases smoothly at higher concentrations. For pentagons, all four pressures grow steadily between $\chi=0.2$ and $\chi=0.4$, by $30$--$60\%$. For squares, the increase is concentrated in the ROI (about $50\%$ for large grains and $40\%$ for small disks), whereas the pressures within the arch increase only by about $10\%$. For triangles, all pressures increase by $20$--$30\%$ between $\chi=0.2$ and $\chi=0.25$; at higher concentrations, the pressure of large grains within the arch remains nearly constant, whereas the pressures in the ROI keep increasing, by a further $35$--$40\%$ up to $\chi=0.4$, as for squares. This is precisely the range of concentrations in which the avalanches of polygonal grains grow most clearly (Fig.~\ref{fig:mean_avalanche_trend}), and it underlies the correlation between arch pressure and $\s$ discussed below. Large disks, which we studied only up to $\chi=0.2$, do not show this increase.

\begin{figure}[tb]
\centering
\includegraphics[width=0.85\columnwidth]{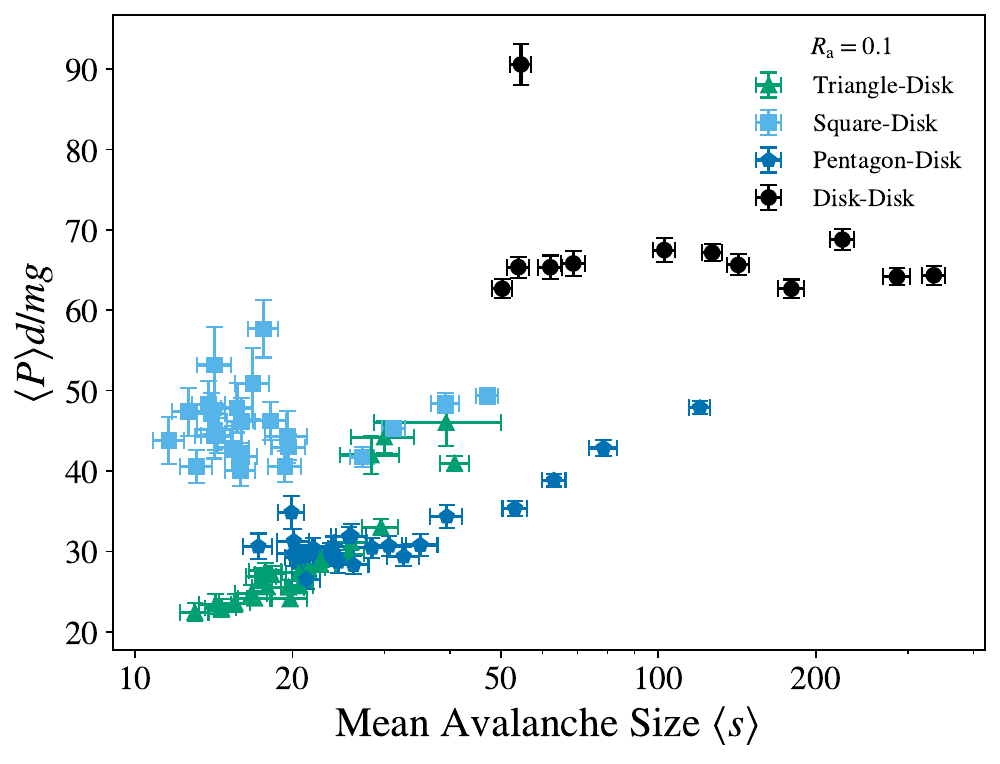}
\caption{Reduced mean pressure of the arch grains (average over both species), $\langle P\rangle d/mg$, as a function of the mean avalanche size $\s$ (logarithmic scale), for $R_{\rm a}=0.1$. Each point corresponds to a given large-grain shape and concentration $\chi$, including the pure large-grain systems ($\chi=0$). Error bars are the corresponding standard errors of the mean.}
\label{fig:s_vs_P}
\end{figure}

When a system presents high mean arch pressures, one may speculate that developing such stressed structures during the discharge required the spontaneous breaking of many transient arches with lower stress that were unable to sustain the material above. This suggests that such high pressure arches occurred after long avalanches on average. This speculation is supported by the fact that pure disks present both the maximum mean avalanche size and the maximum mean arch pressure of all shapes, whereas triangles show the minimum $\s$ and $\langle P\rangle$. Then, if there is a positive correlation between $\s$ and $\langle P\rangle$, it should also be observed in the mixed systems as $\chi$ increases.

To test the above hypothesis, Fig.~\ref{fig:s_vs_P} shows the mean pressure $\langle P\rangle$ of the arches that terminate the avalanches against $\s$, with one point for each large-grain shape and concentration $\chi$. For triangles and pentagons the two quantities are clearly correlated, and both shapes fall on a common increasing trend. This correlation arises mostly from concentrations $\chi>0.2$, where both $\s$ (Fig.~\ref{fig:mean_avalanche_trend}) and the arch pressure (Fig.~\ref{fig:contact_force_1}) increase. For these particle shapes, mixtures whose clogging arches sustain a higher pressure are those that flow longer before clogging. Squares follow a positive correlation, although at somewhat higher pressures, only at the largest $\chi$, where $\s$ grows clearly; since for squares the pressure increase at high $\chi$ takes place mainly in the ROI, the corresponding rise of the arch pressure is modest. For $\chi \lesssim 0.2$, where $\s$ of squares is reduced and the pressures vary little, there is no clear correlation between arch pressure and $\s$. Large disks, in clear contrast with polygonal grains, show a sharp drop in arch pressure as soon as small disks are added; then $\langle P \rangle$ remains essentially constant while $\s$ increases by a factor of about six. Since both $\s$ and $\langle P\rangle$ depend on $\chi$, these correlations do not by themselves establish a causal link, but they are consistent with the scenario described above for polygonal grains. In summary, Fig.~\ref{fig:s_vs_P} suggests that, while polygonal grains behave as intuitively expected ---i.e., the addition of small disks destabilizes arches, which induces larger avalanches, and the successful clogging arches sustain more stress--- disks present a counterintuitive response to the addition of small particles, with clogging arches bearing a constant lower stress not affected by the size of the avalanches.

\section{Conclusions}
We have studied, by means of two-dimensional DEM simulations, how the addition of small disks modifies the clogging of large grains of different shapes (triangles, squares, pentagons and disks) during the discharge of a silo, as a function of the mass fraction $\chi$ and the particle size ratio $R_{\rm a}$, in terms of area, of the additive.

For all large-grain shapes, a sufficiently high concentration of small disks increases the mean avalanche size $\s$ of the large grains. However, the effect of the additive results from a competition between the destabilization of the potential clogging arches and the fraction of the discharged material that corresponds to the additive itself. As a consequence, for squares, pentagons and disks the addition of a small amount of additive reduces $\s$ to some extent, in line with the non-monotonic behavior reported for elongated particles~\cite{bhure2024}. A minimum concentration $\chi$ is needed for the additive to act as a flow facilitator. This detrimental range of concentrations narrows as the additive becomes relatively smaller, and it is wider for squares than for any other shape. Triangles, which clog the most in the pure system, are the exception: any addition of small disks increases their mean avalanche size. Once the additive concentration surpasses the minimum to facilitate flow, the growth of $\s$ with $\chi$ is much faster for disks than for polygons.

The analysis of the clogging arches shows that the additive flattens the arches of squares and pentagons, already at the lowest concentrations and increasingly with $\chi$, whereas the arch geometry of disks and triangles is essentially unaffected. Since squares form flatter arches at concentrations where $\s$ is still reduced, and triangles increase $\s$ without any change in their arch shape, the shape of the arch alone does not determine the avalanche statistics. Stable clogging arches are formed predominantly by large grains, with small disks contributing to the arch mass six to eleven times less than to the bulk mixture. This is consistent with transient arches containing small disks being less likely to become stable. 

Regarding the stresses, the few small disks that become part of a stable arch sustain a much higher pressure than small disks in the surrounding bulk region and than large grains in the same arch. In contrast, and contrary to intuition, large grains in the arch are not more stressed than those in the surrounding bulk, with the only exception of disks--disk systems. Moreover, the mean pressure of the clogging arches correlates positively with $\s$ for triangles and pentagons, weakly for squares, and not at all for disks, suggesting that the mechanism by which the additive enhances the flow differs between polygons and disks. To the best of our knowledge, such  qualitative difference in the stress response of rounded and angular particles has not been reported before. This prompts further investigations to assess the origin of these differences and whether circular grains can be considered a suitable model to infer general qualitative clogging behavior for any granular material.

Our results show that small circular additives, previously established as a passive strategy to reduce clogging of disks and spheres, can also enhance the flow of polygonal grains, but that their efficiency, and even the sign of their effect, depends on the shape of the large grains and on the size and concentration of the additive.

\medskip
\begin{acknowledgments}
This work was supported by CONICET through grant PIP-717 (2021), by FCEyN-UNLPam through grant F65, and by Universidad Tecnol\'ogica Nacional through grant PID MATCLP10087C.
\end{acknowledgments}

\section*{Data availability}
The simulation code and the analysis scripts used to produce the results of this article are openly available~\cite{montero2026code}. The raw simulation data are available from the authors upon reasonable request.

\bibliographystyle{apsrev4-2}
\bibliography{references} 

\end{document}